\documentclass[conference]{IEEEtran}
\usepackage{cite}
\usepackage{amsmath,amssymb,amsfonts}
\usepackage{algorithmic}
\usepackage{graphicx}
\usepackage{textcomp}
\usepackage{xcolor}

\usepackage[hidelinks]{hyperref}
\usepackage{dcolumn}
\usepackage{comment}
\usepackage{bm}
\usepackage{physics}
\usepackage{ulem}
\usepackage{braket}
\usepackage{mathtools}
\usepackage[flushleft]{threeparttable}
\usepackage{orcidlink}
\usepackage{flafter}

\def\BibTeX{{\rm B\kern-.05em{\sc i\kern-.025em b}\kern-.08em
    T\kern-.1667em\lower.7ex\hbox{E}\kern-.125emX}}

\begin{document}

\title{Hybrid Quantum--Classical Proximal Policy Optimization with Variational Quantum Circuits}

\author{
\IEEEauthorblockN{Sheng-Chieh Tseng\orcidlink{0009-0008-0669-8987}}
\IEEEauthorblockA{
\textit{Department of Physics} \\
\textit{National Taiwan University} \\
Taipei 10607, Taiwan \\
\textit{Center for Theoretical Physics} \\
\textit{National Taiwan University} \\
Taipei 10607, Taiwan \\
\texttt{s32214f6612@gmail.com}
}
\and
\IEEEauthorblockN{Samuel Yen-Chi Chen\orcidlink{0000-0003-0114-4826}}
\IEEEauthorblockA{
\textit{Brookhaven National Laboratory} \\
Upton, NY 11973, USA \\
\texttt{ycchen1989@ieee.org}
}
\and
\IEEEauthorblockN{Ying-Jer Kao}
\IEEEauthorblockA{
\textit{Department of Physics} \\
\textit{National Taiwan University} \\
Taipei 10607, Taiwan \\
\textit{Center for Theoretical Physics} \\
\textit{National Taiwan University} \\
Taipei 10607, Taiwan \\
\texttt{yjkao@phys.ntu.edu.tw}\\ (Corresponding author)
}
}

\maketitle

\begin{abstract}
  Variational quantum algorithms (VQAs) provide a promising route for leveraging noisy intermediate-scale quantum (NISQ) devices and quantum simulators in machine learning. In this work, we propose an end-to-end hybrid quantum--classical reinforcement learning (RL) architecture in which a variational quantum circuit (VQC) replaces the conventional deep neural network feature extractor. Using amplitude embedding, we encode a structured partial observation vector (151 features, zero-padded to 256 dimensions) into an 8-qubit quantum state and integrate the resulting quantum representation into the Proximal Policy Optimization (PPO) framework for stable policy updates.

  Experiments on MiniGrid demonstrate that the proposed hybrid PPO agent trains faster and more stably than hybrid baselines built on Advantage Actor--Critic (A2C) and Double Deep Q-Network (DDQN) under a shared 50{,}000-episode budget. On MiniGrid 5 by 5 Empty, PPO reaches the theoretical optimal-return level at approximately 20{,}000 episodes and surpasses the best performance of A2C and DDQN within fewer than 10{,}000 episodes, whereas A2C remains below the optimal level at 50{,}000 episodes and DDQN fails to reach the optimum and exhibits late-stage performance degradation within the same 50{,}000-episode budget. We further observe favorable trainable-parameter efficiency in noiseless simulation: the VQC-based agent, with 303 total trainable parameters (80 quantum; 223 classical), achieves performance comparable to classical baselines requiring on the order of 1000 parameters.
\end{abstract}

\begin{IEEEkeywords}
  quantum machine learning, deep reinforcement learning, variational quantum circuits, proximal policy optimization
\end{IEEEkeywords}

\section{Introduction}

Deep reinforcement learning (DRL), a subfield of reinforcement learning (RL), has achieved strong performance in complex decision-making and control tasks, from high-dimensional visual navigation to strategic games \cite{mnih2015human,levine2016end,vinyals2019grandmaster}. However, improving DRL performance often requires larger models and substantial parameter growth \cite{hilton2023scaling}, motivating interest in quantum models that may offer favorable trainable-parameter efficiency and expressibility in selected settings \cite{abbas2021power}. Variational quantum algorithms (VQAs) are a central paradigm for noisy intermediate-scale quantum (NISQ) devices \cite{bharti2022noisy, cerezo2021variational, o2016scalable}, combining quantum circuits over large Hilbert spaces with classical optimization. They have been applied to quantum chemistry \cite{peruzzo2014variational,o2016scalable,dalton2024quantifying,zhang2023variational}, combinatorial optimization \cite{farhi2014quantum,zhou2020quantum,hadfield2019quantum,egger2021warm,harrigan2021quantum}, quantum machine learning \cite{li2023pqlm,chen2022QLSTM,siemaszko2023rapid,perez2020data,mitarai2018quantum,farhi2018classification}, and quantum reinforcement learning (QRL) \cite{chen2020VQDQN,lockwood2020reinforcement,skolik2022quantum,chen2023QLSTM_RL,chen2024efficient,kolle2024quantum,yun2022quantum,meyer2022survey}.

Despite these prospects, practical hybrid QRL systems face three key challenges. First, many hybrid approaches rely on classical front-end processing or explicit dimensionality reduction before quantum computation \cite{mari2020transfer}, and such choices can materially affect model effectiveness \cite{shinde2025influence}, making it difficult to isolate the representational contribution of variational quantum circuits (VQCs). Second, parameterized quantum circuits remain difficult to train because of flat or ill-conditioned optimization landscapes \cite{mcclean2018barren,holmes2022connecting}, motivating recent work on RL-based initialization for deep VQCs \cite{peng2025breaking}. Third, the RL optimization strategy itself strongly affects the stability of hybrid training dynamics. These challenges motivate an end-to-end hybrid QRL framework with reduced classical preprocessing and improved optimization stability.

To address these limitations, we propose an end-to-end hybrid quantum--classical RL architecture that integrates VQCs into the Proximal Policy Optimization (PPO) framework \cite{schulman2017proximal,kolle2024study,kruse2023variational,nagy2021photonic,druagan2022quantum}. PPO is adopted to stabilize hybrid policy updates. Instead of using a deep classical feature extractor or explicit dimensionality reduction, we employ amplitude embedding \cite{mottonen2004transformation} to encode the full 151-dimensional symbolic MiniGrid observation vector, zero-padded to $2^N$, into an 8-qubit quantum state. This design allows the VQC to serve as the primary representation-learning module while preserving the end-to-end structure of the RL pipeline.

We validate the proposed framework on MiniGrid tasks by evaluating convergence stability, trainable-parameter efficiency, scalability across environment sizes and qubit settings, and robustness in sparse-reward crossing environments.

The contributions of this work are as follows:
\begin{enumerate}
  \item We propose an end-to-end hybrid quantum--classical PPO architecture in which a VQC serves as the primary representation-learning module.
  \item We use amplitude embedding to encode the full 151-dimensional symbolic MiniGrid observation into an 8-qubit quantum state, enabling direct processing without explicit dimensionality reduction.
  \item We demonstrate that the hybrid PPO agent achieves more stable and sample-efficient training than hybrid Advantage Actor--Critic (A2C) and Double Deep Q-Network (DDQN) baselines, while showing favorable trainable-parameter efficiency in noiseless simulation.
  \item We analyze environment size, qubit count, and sparse-reward crossing tasks, showing that additional qubits are more beneficial in larger environments, whereas sparse-reward tasks remain mainly limited by exploration.
\end{enumerate}

\section{Related Work}

\subsection{Hybrid Quantum Reinforcement Learning}

Hybrid QRL has developed along several algorithmic directions. Value-based approaches have used VQCs as Q-learning- or deep Q-network (DQN)-style function approximators for discrete control and navigation tasks, including Rainbow-based extensions and entanglement/circuit-level analyses \cite{chen2020VQDQN,lockwood2020reinforcement,skolik2022quantum,park2024over}. Beyond value-based methods, prior work has explored actor--critic and policy-learning formulations for stochastic or continuous settings, offline model-based QRL, recurrent and memory-aware architectures, and multi-agent settings \cite{kolle2024quantum,kruse2023variational,nagy2021photonic,druagan2022quantum,eisenmann2024model,chen2023QLSTM_RL,chen2024efficient,yun2022quantum}. Survey studies have further synthesized the broader QRL landscape, applications, and open challenges \cite{meyer2022survey}.

Overall, prior work establishes the breadth of QRL across multiple algorithmic settings. However, many studies remain centered on proof-of-concept tasks or hybrid designs in which substantial classical components still perform much of the feature extraction, stabilization, or temporal modeling \cite{meyer2022survey}. This motivates an end-to-end QRL design in which the VQC retains the primary representational role while being paired with a stable policy-optimization framework.

\subsection{Input Encoding, Trainability, and Optimization}

A related line of work studies encoding strategies and hybrid classical--quantum architectures. Broader quantum machine learning studies have established hybrid transfer-learning pipelines, circuit-learning classifiers, and quantum sequence models as trainable classical--quantum architectures \cite{mari2020transfer,mitarai2018quantum,farhi2018classification,li2023pqlm,chen2022QLSTM,siemaszko2023rapid}. For encoding, data re-uploading and amplitude-based state preparation offer complementary mechanisms for injecting classical features into quantum circuits, with amplitude embedding providing qubit-efficient high-dimensional representations at the cost of state-preparation overhead \cite{perez2020data,mottonen2004transformation}. In RL settings, however, many hybrid designs still rely on classical preprocessing, learned front ends, or dimensionality reduction before the quantum stage \cite{mari2020transfer}; such choices can materially affect model effectiveness and obscure the VQC’s representational contribution \cite{shinde2025influence}.

Trainability imposes another constraint on hybrid QRL architectures. Parameterized quantum models can suffer from difficult optimization landscapes, including barren plateaus and expressibility--gradient trade-offs \cite{mcclean2018barren,holmes2022connecting}, while RL further introduces noisy returns, nonstationary targets, and coupled policy/value updates. PPO stabilizes policy optimization by clipping policy updates \cite{schulman2017proximal}, and recent QRL studies have examined VQC optimization and circuit-design choices in policy-learning and continuous-control settings \cite{kolle2024study,kruse2023variational,nagy2021photonic,druagan2022quantum,kolle2024quantum}. Nevertheless, an end-to-end hybrid RL formulation that combines minimal classical preprocessing, qubit-efficient structured-observation encoding, and PPO-based training stability remains underexplored.

\section{Method}

\subsection{Agent Architecture}

\begin{figure}
  \centering
  \includegraphics[width = 0.9\columnwidth]{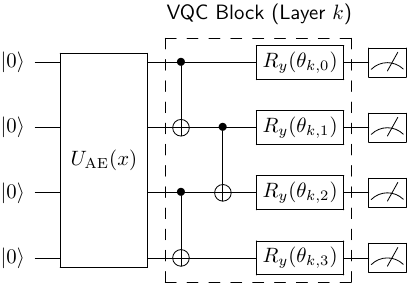}
  \caption{{\bfseries VQC architecture.} Simplified 4-qubit schematic of the VQC block used as the quantum feature extractor. The circuit applies amplitude embedding $U_{AE}(\hat{x})$, repeated CNOT--$R_y(\theta_{k,i})$ layers, and Pauli-$Z$ measurements to produce the latent vector. Experiments use the corresponding 8-qubit implementation.}
  \label{Fig:VQC_Architecture}
\end{figure}

Fig.~\ref{Fig:VQC_Architecture} presents the proposed VQC, serving as the primary feature extractor in our RL framework. To satisfy the normalization constraints of amplitude embedding, the input feature vector is projected onto the unit hypersphere, $\hat{x}=\tilde{x}/\lVert \tilde{x} \rVert_2$, and encoded into an $N$-qubit quantum state $\ket{\psi(x)}=U_{AE}(\hat{x})\ket{0}^{\otimes N}$. In this implementation, $N=8$ qubits provide a Hilbert space dimension of $2^N=256$, sufficient to represent the full observation space after zero-padding. This configuration avoids deep classical feature extractors, such as convolutional neural networks (CNNs) or deep neural networks (DNNs), as well as explicit dimensionality-reduction methods, such as principal component analysis (PCA) or autoencoders, making the VQC the primary representational bottleneck.

Following data encoding, a hardware-efficient variational ansatz $U(\theta)$ is applied. The ansatz design was chosen to balance expressivity, trainable-parameter efficiency, and computational cost. We use a CNOT entangling structure to introduce inter-qubit correlations after amplitude embedding while keeping the circuit simple and scalable. The trainable gates are restricted to $R_y$ rotations rather than general rotation gates such as \texttt{Rot}, reducing the number of trainable parameters per layer. Each layer $k$ consists of a CNOT entangling subcircuit with a fixed connectivity topology, followed by parameterized single-qubit rotations $R_y(\theta_{k,i})$, where $\theta_{k,i}$ denotes the trainable parameter for qubit $i$ at layer $k$. We set the circuit depth to 10 layers as a practical compromise between representational capacity, trainability, and simulation time. The quantum process concludes by measuring local Pauli-$Z$ observables, $z_i=\langle Z_i \rangle_{\psi(x,\theta)}$, on all qubits. These measurements form a compact latent feature vector $z \in \mathbb{R}^{N}$, which is passed to the downstream policy and value networks.

\begin{figure}
  \centering
  \includegraphics[width = 0.7\columnwidth]{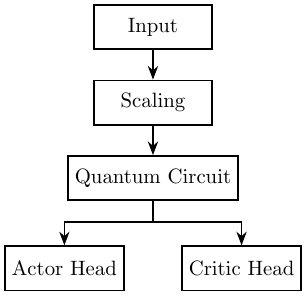}
  \caption{{\bfseries Hybrid quantum--classical model flowchart.} The end-to-end PPO agent processes the full symbolic observation through trainable input scaling, a VQC feature extractor, and separate linear actor and critic heads for policy and value estimation. For the classical baseline, the scaling layer and VQC are replaced by a three-layer DNN while the remaining PPO pipeline is kept unchanged.}
  \label{Fig:Model_Flowchart}
\end{figure}

This quantum module is integrated into the end-to-end hybrid quantum--classical architecture illustrated in Fig.~\ref{Fig:Model_Flowchart}. Given a raw symbolic observation vector $x \in \mathbb{R}^{d}$, the model first applies a trainable, element-wise scaling layer $s \in \mathbb{R}^{d}$ to rescale individual features, defined as $\tilde{x}=s \odot x$. This learned reweighting adjusts the relative scales of input features before amplitude embedding. Within the PPO framework \cite{schulman2017proximal}, the latent vector $z$ is fed into two heads: an actor head that outputs action logits defining the policy distribution and a critic head that estimates the state value. Both heads are implemented as single-layer linear networks so that the representational capacity is derived primarily from the VQC rather than classical post-processing. During optimization, quantum gradients are estimated using differentiable circuit evaluation, such as the parameter-shift rule, while classical gradients are computed by standard backpropagation. Thus, the conventional DNN feature extractor is replaced by the VQC shown in Fig.~\ref{Fig:VQC_Architecture}, allowing the model to exploit the quantum state space for representation learning.

To avoid loss of critical information from conventional dimensionality reduction techniques, such as PCA, and to address partial observability in reinforcement learning tasks, we do not use classical dimensionality reduction. We also omit front-end classical neural networks, such as CNNs or DNNs, to prevent performance gains from being obscured by classical preprocessing. This design keeps the VQC as the primary representational bottleneck and enables a more direct evaluation of the quantum component's contribution to feature learning and decision making.

For data encoding, we use amplitude embedding to map the full observation vector into a quantum state. Compared with schemes requiring more qubits, amplitude embedding offers greater resource efficiency. However, the raw observation features have substantially different dynamic ranges. Because amplitude embedding requires projection onto the unit hypersphere, where the squared amplitudes sum to one, direct normalization can over-compress features with small or highly heterogeneous ranges and reduce their effectiveness. We therefore introduce an element-wise trainable scaling layer to rebalance feature weights before amplitude embedding.

Specifically, we expand the full 151-dimensional observation vector to 256 dimensions via zero-padding to match the 8-qubit Hilbert-space dimension. This preserves the original raw-feature structure while allowing the quantum circuit to process complete, uncompressed observations in the high-dimensional quantum state space.

Additionally, amplitude embedding reduces classical parameter overhead. In our streamlined configuration, the model has only 303 trainable parameters: 151 in the scaling layer, 80 in the VQC, and 63 and 9 in the actor and critic heads, respectively. In contrast, using a conventional linear preprocessing layer would require up to 1,216 parameters for that layer alone. Avoiding this additional classical transformation reduces confounding from classical preprocessing and supports a clearer assessment of the VQC's representational role.

\subsection{Environment Setup}

Experiments were conducted on the MiniGrid environment suite \cite{chevalier2023minigrid}, a standard benchmark for partially observable grid-world navigation. At each time step, the agent receives an egocentric partial observation and selects an action from a discrete action set to reach a goal location.

\begin{figure*}
  \centering
  \includegraphics[width = 1.8\columnwidth]{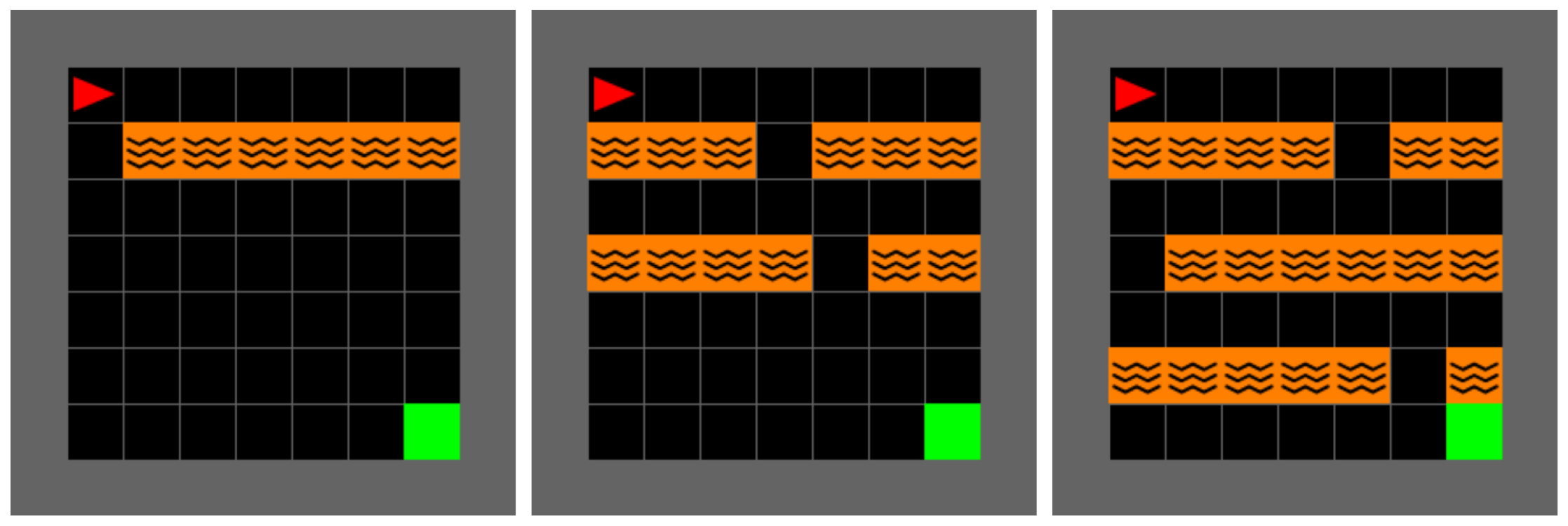}
  \caption{{\bfseries \texttt{LavaCrossing} environment.} Visualization of \texttt{LavaCrossing} environments with increasing complexity. The agent (red triangle) must navigate narrow corridors and avoid hazardous lava tiles to reach the goal (green square), with unsafe moves causing early termination and sparse rewards.}
  \label{Fig:Lava_Crossing_Env}
\end{figure*}

\textbf{Tasks.} We first evaluate sample efficiency and learning stability on \texttt{Empty} environments of increasing sizes (from $5 \times 5$ up to $16 \times 16$), which contain no obstacles and mainly test exploration and credit assignment under partial observability. We then assess robustness in constrained topologies using \texttt{SimpleCrossing} and \texttt{LavaCrossing} (see Fig.~\ref{Fig:Lava_Crossing_Env}), where the agent must navigate through narrow corridors and avoid impassable (or hazardous) regions to reach the target.

\textbf{Observations.} The observation is composed of (i) the agent orientation encoded as a 4-dimensional one-hot vector, and (ii) a $7 \times 7$ egocentric field-of-view represented by a $7 \times 7 \times 3$ tensor using the standard MiniGrid symbolic encoding (three discrete channels, e.g., object type, color, and state). We flatten and concatenate these components into a single vector of dimension $7\times7\times3 + 4 = 151$, which is used as the input to both the classical baseline and the proposed hybrid model.

\textbf{Rewards and terminations.} We follow the default MiniGrid reward convention for each task. In these settings, reward is primarily delivered upon successfully reaching the goal (optionally scaled by remaining steps under the environment’s default setting), while non-terminal steps yield zero reward. In crossing variants, unsafe behaviors (e.g., entering hazardous tiles in \texttt{LavaCrossing}, as depicted in Fig.~\ref{Fig:Lava_Crossing_Env}) trigger early termination according to the environment definition, thereby creating a sparse-reward and exploration-challenging regime.

\textbf{Action space.} The discrete action space contains 7 actions under the standard MiniGrid interface. Although only a subset of primitives (e.g., turn left, turn right, move forward) changes the agent state in our chosen tasks, we output the full 7-dimensional policy distribution to keep the architecture general and consistent across environments.

\subsection{Training Protocol and Baselines}
\label{sec:training_protocol}

Within each comparison, all models use the same observation representation, action space, and interaction budget. More difficult crossing tasks are evaluated with larger episode budgets to allow for longer exploration. The default VQC-PPO agent uses 8 qubits and 10 variational layers, while the scalability study varies the qubit count from 8 to 13. For an $N$-qubit VQC, the model has 151 input-scaling parameters, $10N$ quantum parameters, and linear actor--critic heads, giving $159+18N$ trainable parameters; the default 8-qubit model has 303 parameters. For the classical PPO baseline, the scaling layer and VQC are replaced by a three-layer ReLU DNN of size $(151,h,h,h)$, with the hidden width $h$ controlling the parameter count. The downstream actor--critic structure and PPO training pipeline are kept consistent with the VQC-PPO agent, although the head input dimension changes with $h$.

For the algorithmic comparison among PPO, A2C, and DDQN, all three VQC-based agents are trained for a shared 50,000-episode budget and use a simple set of commonly used hyperparameters without method-specific tuning: learning rate $=1 \times 10^{-4}$, entropy coefficient $=0.01$, and value-function coefficient $=0.5$, with the PPO clip range set to 0.2. A2C uses the same applicable model and training hyperparameters as PPO, excluding PPO-specific clipping, whereas DDQN uses the same applicable optimization settings but replaces the actor--critic heads with an action-value output head. For the PPO-based VQC--DNN comparison, VQC and DNN hyperparameters are independently optimized with Optuna using the same search space and tuning budget. In this optimized setting, the DNN uses clip range $=0.27$, learning rate $=5 \times 10^{-3}$, entropy coefficient $=0.03$, and value-function coefficient $=0.74$, whereas the VQC uses clip range $=0.24$, learning rate $=6 \times 10^{-3}$, entropy coefficient $=0.01$, and value-function coefficient $=0.9$. Learning curves are averaged over 10 independent seeds.

\section{Results}

\subsection{Performance Stability and Convergence in Basic Environments}

\begin{figure*}
  \centering
  \includegraphics[width=1.9\columnwidth]{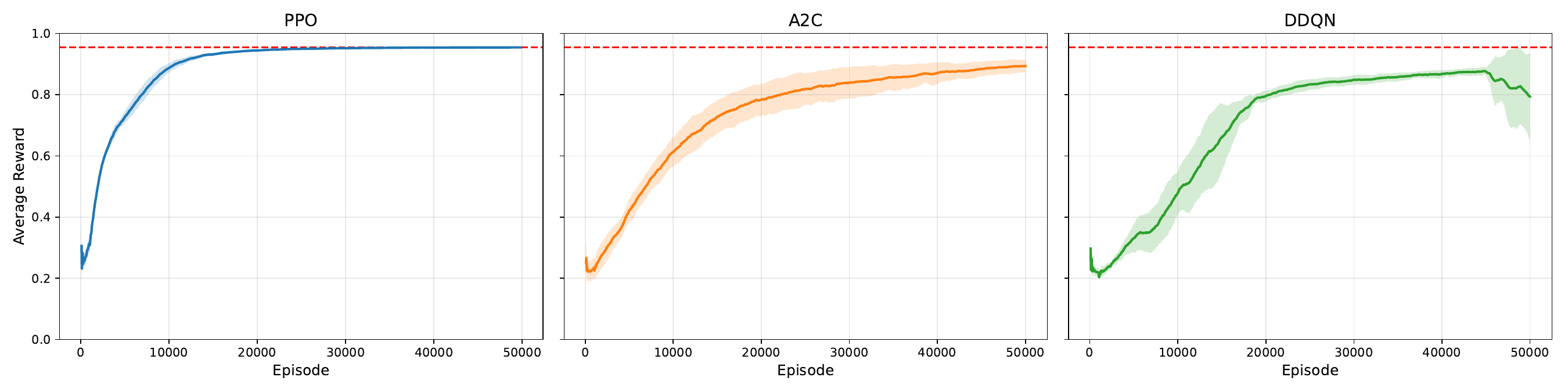}
  \caption{{\bfseries Comparison of hybrid PPO, A2C, and DDQN.} Under a shared 50,000-episode budget on MiniGrid $5 \times 5$ Empty, PPO reaches the theoretical optimal-return level at about 20,000 episodes and surpasses the best A2C/DDQN performance within fewer than 10,000 episodes. A2C remains below the optimum, while DDQN shows late-stage degradation. Solid lines show the mean over 10 seeds, and shaded regions denote $\pm$ one standard deviation. The red dashed line denotes the theoretical optimal-return level.}
  \label{Fig:combined_Result}
\end{figure*}

The experimental evaluation begins with initial benchmarks in the MiniGrid $5 \times 5$ Empty environment. As visualized in Fig.~\ref{Fig:combined_Result}, all three VQC-based agents are trained under a shared 50{,}000-episode budget. PPO shows the fastest convergence and the smallest run-to-run variation: it surpasses the best performance reached by A2C and DDQN within fewer than 10{,}000 episodes and reaches the theoretical optimal-return level at approximately 20{,}000 episodes. In contrast, A2C improves gradually but remains below the optimal level at 50{,}000 episodes. DDQN shows early learning progress but fails to reach the optimum and becomes unstable in the later stage, leading to performance degradation within the same 50{,}000-episode budget. This comparison underscores the hybrid PPO’s ability to mitigate common reinforcement learning pitfalls, such as sample inefficiency and training instability.

\subsection{Trainable-Parameter Efficiency in Noiseless Simulation}

\begin{figure}
  \centering
  \includegraphics[width = 0.85\columnwidth]{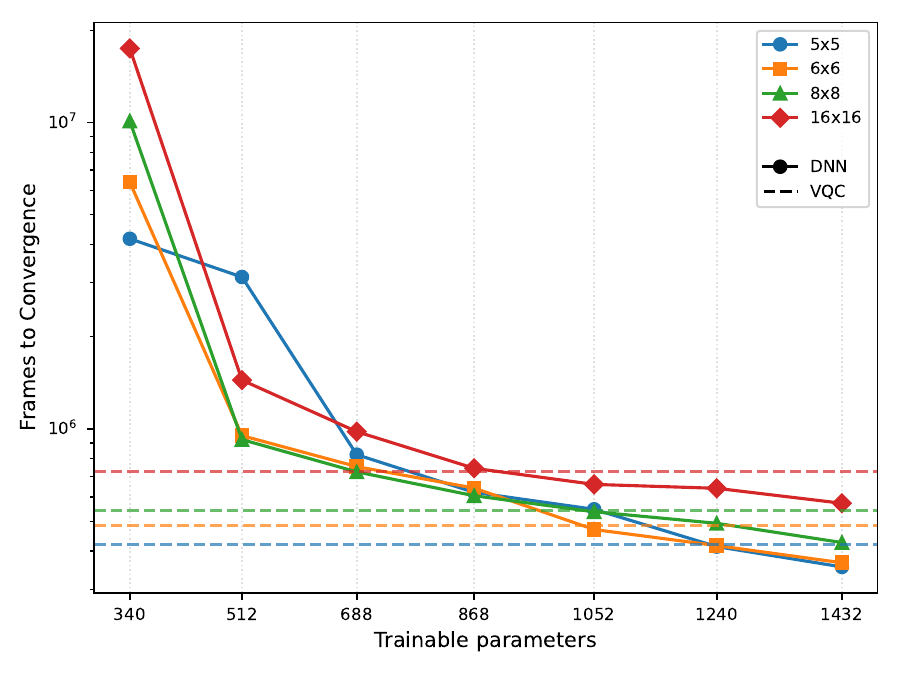}
  \caption{{\bfseries Convergence efficiency vs. parameter complexity in \texttt{MiniGrid-Empty} with shared hyperparameters.} Classical DNN baselines with varying parameter counts are compared against a fixed 303-parameter VQC agent on \texttt{MiniGrid-Empty} tasks. Solid curves denote DNN results, and horizontal dashed lines denote VQC performance for the same environment size.}
  \label{Fig:PPO_Result}
\end{figure}

\begin{figure}
  \centering
  \includegraphics[width = 0.9\columnwidth]{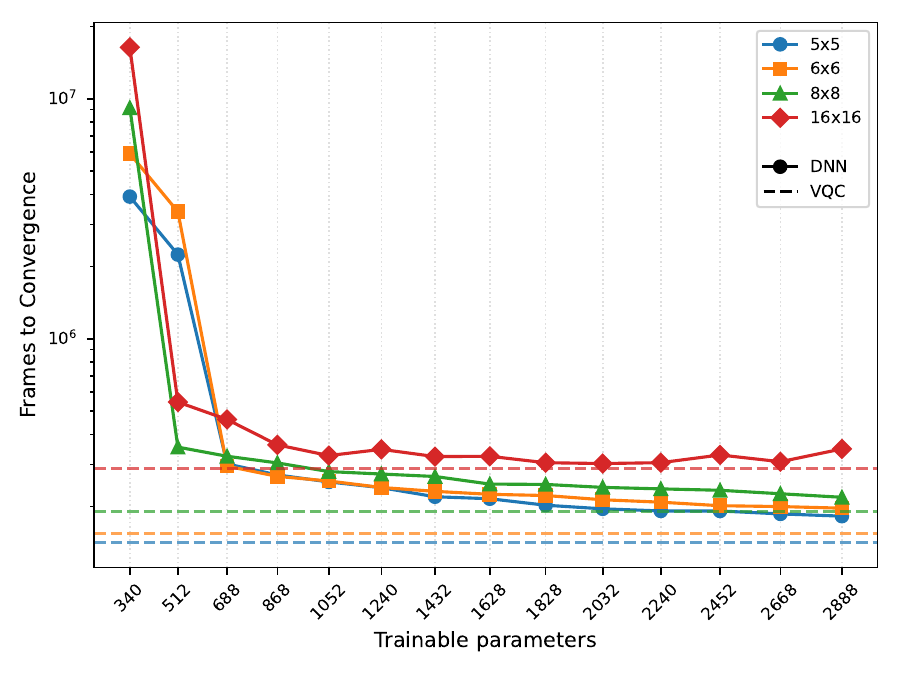}
  \caption{{\bfseries Convergence efficiency vs. parameter complexity in \texttt{MiniGrid-Empty} with optimized hyperparameters.} DNN and VQC models are compared after independent hyperparameter tuning. The VQC with 303 trainable parameters uses fewer trainable parameters in smaller environments, while optimized DNN baselines narrow the gap in the largest setting.}
  \label{Fig:PPO_Result_OP}
\end{figure}

Fig.~\ref{Fig:PPO_Result} and Fig.~\ref{Fig:PPO_Result_OP} extend this comparative analysis to environments of varying dimensionality by benchmarking the sample efficiency of the hybrid VQC against classical DNN baselines under two different hyperparameter settings. We report convergence in terms of cumulative environment frames, which quantify the total number of interaction steps accumulated across episodes. The convergence criterion is defined as the point at which the 1{,}000-episode moving-average return exceeds 99\% of the theoretical optimal policy. Empirical results demonstrate the superior sample efficiency of the VQC, which reaches convergence with substantially fewer interaction frames than most classical configurations.

Fig.~\ref{Fig:PPO_Result} compares the VQC and DNN PPO agents under the shared hyperparameter setting described in Section~\ref{sec:training_protocol}. Increasing the number of parameters improves model performance, leading to faster convergence. For an environment size of $5 \times 5$, the DNN requires 1,240 parameters to achieve performance comparable to the VQC. For environment sizes of $6 \times 6$ and $8 \times 8$, the DNN requires 1,052 parameters to reach VQC-comparable performance. When the environment size is expanded to $16 \times 16$, the DNN requires 868 parameters to attain comparable performance under this shared-hyperparameter setting. Overall, as the environment size increases, the trainable-parameter-count advantage of the VQC diminishes; nevertheless, it still achieves comparable performance using approximately one-third of the parameters required by the DNN.

Fig.~\ref{Fig:PPO_Result_OP} reports the independently optimized setting obtained from the Optuna search described in Section~\ref{sec:training_protocol}. In subsequent experiments, the VQC applied to the \texttt{SimpleCrossing} and \texttt{LavaCrossing} environments uses this same set of hyperparameters. Under this independently optimized setting, analysis of the DNN performance trajectories reveals a clear scaling trend: although increasing the number of trainable parameters initially accelerates convergence, the improvement eventually saturates, exhibiting diminishing returns in which further capacity expansion yields only marginal gains in sample efficiency. The comparison further indicates a dependence on environmental complexity. In the larger $16 \times 16$ environment, classical DNNs require substantial capacity (exceeding $10^3$ parameters) to approximate the convergence speed of the VQC in this optimized setting. In lower-dimensional settings, the VQC similarly maintains a clear advantage, converging faster than classical models even when compared with architectures whose parameter counts are nearly an order of magnitude larger. These findings suggest that the VQC leverages the high-dimensional Hilbert space to form effective representations with a compact trainable-parameter footprint under the evaluated noiseless settings.

\subsection{Scalability and Resource Allocation}

\begin{figure}
  \centering
  \includegraphics[width = 0.9\columnwidth]{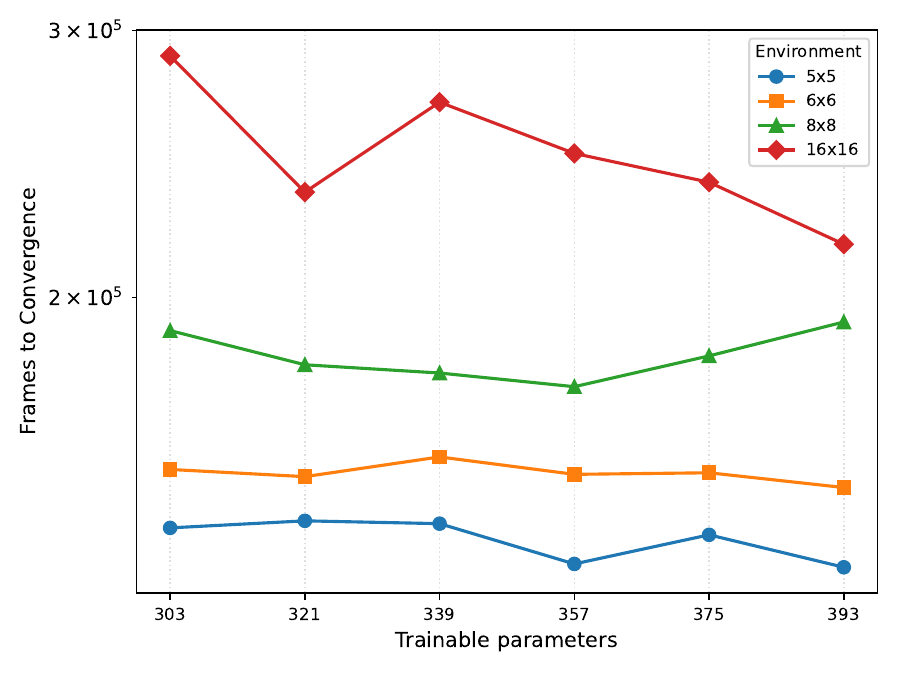}
  \caption{{\bfseries Scalability of the hybrid quantum--classical policy with increasing qubit count.} Frames to convergence are reported on a log scale for VQC agents with increasing trainable parameters induced by larger qubit counts, using a convergence threshold of 99\% of the theoretical optimal score. Additional qubits have limited effect in $5 \times 5$ -- $8 \times 8$ tasks but are associated with improved sample efficiency in the $16 \times 16$ setting.}
  \label{Fig:QPPO_Result}
\end{figure}

The relationship between quantum resource allocation and task complexity is further analyzed in Fig.~\ref{Fig:QPPO_Result}. When the environment complexity is increased to a $16 \times 16$ grid, a clear correlation emerges between the number of qubits and convergence speed. The results indicate that increasing the qubit count can improve the model's effective capacity, enabling it to better capture the nuances of higher-complexity observation--policy mappings. This scalability is relevant for QRL, as it suggests that additional quantum resources can improve sample efficiency in more complex settings, without clear evidence of severe trainability degradation within the qubit counts and circuit depths considered.

\subsection{Adaptability in Sparse-Reward Environments}

\begin{figure*}
  \centering
  \includegraphics[width = 1.9\columnwidth]{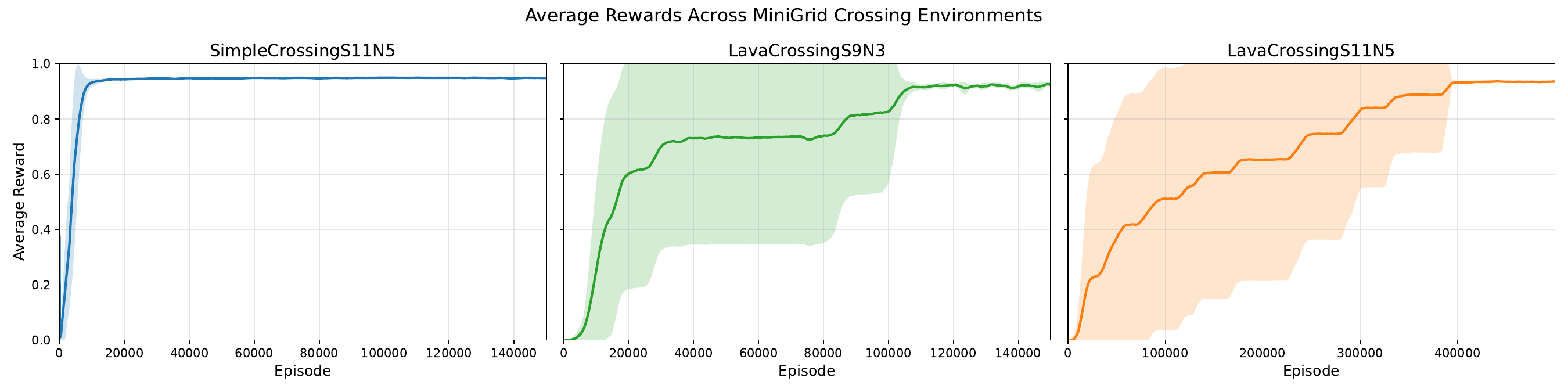}
  \caption{{\bfseries Convergence analysis in complex crossing environments.} The VQC-PPO agent is evaluated on \texttt{SimpleCrossingS11N5} and two \texttt{LavaCrossing} settings. Solid lines show the mean over 10 independent seeds, and shaded regions denote $\pm$ one standard deviation. Lava hazards induce sparse-reward plateaus and increased run-to-run variability, while extended training enables all S11N5 runs to converge.}
  \label{Fig:Crossing_Result}
\end{figure*}

Finally, the model's robustness is evaluated in the \texttt{SimpleCrossing} and \texttt{LavaCrossing} tasks across varying levels of complexity, as shown in Fig.~\ref{Fig:Crossing_Result}. In the hazard-free \texttt{SimpleCrossing} (S11N5) environment, the agent demonstrates rapid policy acquisition, converging within approximately 10{,}000 episodes. Conversely, the \texttt{LavaCrossing} tasks introduce fatal hazards and early termination, creating a severe exploration bottleneck. Our results show that increasing environmental complexity leads to slower learning and greater run-to-run variability. In the intermediate S9N3 setting, the mean return gradually improves, and by approximately 110{,}000 episodes, nearly all seeds reach a high-return regime. In the highly constrained S11N5 setting, learning is substantially slower and initially exhibits large variability across seeds; however, with extended training, all seeds eventually converge to a high-return regime by approximately 400{,}000 episodes. These results indicate that increasing task complexity primarily prolongs sparse-reward exploration rather than preventing convergence.

\section{Discussion}

\subsection{Trainable-Parameter Efficiency and Algorithmic Stability}

The experimental results suggest that the proposed VQC-PPO architecture achieves favorable trainable-parameter efficiency in noiseless simulation by using amplitude embedding and variational measurement as a compact representational bottleneck. With only 303 trainable parameters, compared with DNN baselines requiring on the order of $10^3$ parameters to reach similar convergence behavior, the model compresses the 151-dimensional symbolic observation into a low-dimensional quantum-derived latent representation while retaining sufficient policy-relevant information for the evaluated MiniGrid navigation tasks. Importantly, this compression is achieved without an explicit classical dimensionality-reduction module, helping isolate the representational contribution of the VQC. However, the results also indicate that this advantage depends on the surrounding RL optimization framework. PPO appears particularly suitable for hybrid VQC training because its clipped on-policy updates help stabilize the coupled optimization of quantum and classical parameters. In contrast, less constrained actor--critic or value-based updates are more susceptible to slower learning or late-stage instability, suggesting that algorithmic stability is a critical factor when replacing classical feature extractors with VQCs.

\subsection{Scalability and Sparse-Reward Limitations}

The scalability experiments show that the benefit of increasing qubit count is closely tied to task complexity. In smaller environments, the baseline circuit already appears to provide sufficient capacity, so additional qubits offer limited improvement. In larger environments, where the observation--policy mapping becomes more demanding, increasing the qubit count provides a clearer benefit by expanding the available representational capacity. Thus, qubit scaling should be interpreted as a task-dependent resource-allocation strategy rather than a uniformly beneficial increase in model size. The sparse-reward crossing tasks further reveal a complementary limitation: the main bottleneck is not necessarily the VQC's policy-representation capacity, but the outer-loop exploration process. The prolonged low-reward plateau followed by rapid improvement in \texttt{LavaCrossing} indicates that once a successful trajectory is discovered, the hybrid agent can efficiently refine its policy. Therefore, future improvements in sparse-reward settings may require stronger exploration mechanisms, curriculum learning, or auxiliary objectives in addition to scaling the quantum representation itself.

\subsection{Limitations and Future Work}

Despite the encouraging results, this study has several limitations. First, the empirical evaluation is limited to MiniGrid with symbolic partial observations, so it remains unclear whether the same advantages extend to visually rich environments, continuous-control tasks, or domains with more complex action and transition structures. Second, although amplitude embedding directly encodes the full 151-dimensional observation vector without explicit classical dimensionality reduction, high-fidelity state preparation can be costly and may require substantial circuit depth on practical NISQ hardware. Thus, the present results should be viewed primarily as evidence of algorithmic potential rather than a complete demonstration of near-term hardware advantage. Third, the trainable-parameter-efficiency benefit observed in simulation becomes less pronounced as task complexity increases, particularly in larger environments where optimized classical baselines approach the sample efficiency of the proposed model. Finally, in sparse-reward settings such as \texttt{LavaCrossing}, exploration remains the dominant bottleneck, indicating that representation quality alone is insufficient to remove prolonged reward-discovery phases.

These limitations suggest several directions for future work. A primary priority is to evaluate the proposed framework across broader tasks and observation modalities to clarify when VQC-based feature extractors offer clear advantages over classical alternatives. Another direction is to develop hardware-aware quantum encodings and ansatz designs, especially direct-encoding circuits that avoid prohibitively deep state preparation while remaining compatible with real-device gate sets, connectivity constraints, and noise characteristics. Future work should also study noise-aware training and evaluate the method using noisy quantum simulators with realistic noise models before deployment on real quantum hardware. Finally, integrating stronger exploration mechanisms or auxiliary learning objectives into the hybrid PPO framework may help alleviate the sparse-reward bottleneck in more challenging environments.

\section{Conclusion}
In this work, we proposed an end-to-end hybrid quantum--classical reinforcement learning framework based on PPO, in which a VQC replaces the conventional deep neural network feature extractor and serves as the primary representation learning module. Using amplitude embedding, the full 151-dimensional symbolic observation vector in MiniGrid is mapped directly into an 8-qubit quantum state without explicit dimensionality reduction, enabling the model to process uncompressed observations while maintaining a compact architecture. Across the evaluated tasks, the experimental results show that the PPO-based hybrid formulation provides substantially more stable and sample-efficient training than the corresponding hybrid A2C and DDQN baselines. In the MiniGrid $5 \times 5$ Empty environment, under a shared 50{,}000-episode budget, PPO reaches the theoretical optimal-return level at approximately 20{,}000 episodes and surpasses the best A2C and DDQN performance within fewer than 10{,}000 episodes, whereas A2C remains below the optimal level at 50{,}000 episodes and DDQN fails to reach the optimum while exhibiting late-stage performance degradation within the same 50{,}000-episode budget. The results also indicate favorable trainable-parameter efficiency in noiseless simulation: the VQC-based agent achieves performance comparable to that of classical DNN baselines while using only 303 trainable parameters, whereas the classical alternatives require on the order of $10^3$ parameters. In addition, the scaling experiments suggest that increasing the qubit count becomes more beneficial as task complexity grows, particularly in larger environments such as $16 \times 16$, while the gains remain limited in smaller settings. Evaluations on \texttt{SimpleCrossing} and \texttt{LavaCrossing} further show that the proposed model can eventually learn robust policies in sparse-reward environments with obstacles, although exploration remains the dominant bottleneck in these tasks. Taken together, these findings support the practical relevance of VQC-based feature extraction as a trainable-parameter-efficient alternative in the evaluated noiseless hybrid RL settings, while also clarifying the conditions under which its advantages are most pronounced. Future work should therefore examine implementation on real quantum hardware, improve trainability and scalability under more realistic noise and resource constraints, and integrate stronger exploration mechanisms to better address sparse-reward environments.

\bibliographystyle{IEEEtran}
\bibliography{bib/ref,bib/qc,bib/qml_examples,bib/vqc,bib/qt,bib/barren_plateau,bib/classical_ai,bib/RL,bib/QCE}

\end{document}